\documentclass[12pt]{amsart}
\usepackage{amsmath,amsthm,amsfonts,amssymb,indentfirst,booktabs}

\theoremstyle{plain}
\newtheorem{theorem}{Theorem}[section]
\theoremstyle{definition}
\newtheorem{definition}[theorem]{Definition}
\newtheorem{lem}[theorem]{Lemma}
\newtheorem{cor}[theorem]{Corollary}
\newtheorem{exa}[theorem]{Example}
\newtheorem{rem}[theorem]{Remark}

\newcommand{\F}{\mathbb{F}}
\newcommand{\Z}{\mathbb{Z}}
\DeclareMathOperator{\rank}{rank}
\DeclareMathOperator{\Hull}{Hull}
\DeclareMathOperator{\Supp}{Supp}
\DeclareMathOperator{\Tr}{Tr}
\DeclareMathOperator{\ord}{ord}

\begin{document}
\raggedbottom

\title[Double circulant codes from higher order cyclotomy]{Double circulant codes from\\higher order cyclotomy}
\author[  Xinpeng Bian \& Minjia Shi \& Patrick Sol\'e ]{  Xinpeng Bian  \& Minjia Shi \&
	Patrick Sol\'e }

\thanks{Xinpeng Bian is with School of Mathematics, Southwest Jiaotong University, Chengdu, Sichuan, 610097, China, e-mail: xpbian297@163.com}

\thanks{Minjia Shi is with Key Laboratory of Intelligent Computing Signal Processing, Ministry of Education,
	School of Mathematical Sciences, Anhui University, Hefei, Anhui, 230601, China, e-mail: smjwcl.good@163.com}

\thanks{Patrick Sol\'e is with I2M, Aix-Marseille Univ., CNRS, 13 009 Marseilles, France, e-mail: sole@enst.fr }

\begin{abstract}
Double circulant codes over finite fields, either pure or bordered, have been studied for more than fifty years. We study them by means of cyclotomic numbers. This leads to an algebraic characterization of the dimension of their hulls and to arithmetic criteria for self-duality and LCDness. Over $\F_2$, we determine the number of codes with a given hull dimension. For fixed cyclotomic class size $f$, we obtain infinite sequences of binary double circulant LCD codes of rate $1/2$ with asymptotic relative minimum distance at least $H_2^{-1}(1/(2f))$, where $H_2$ is the binary entropy function. For odd $f$, we obtain the bound $H_2^{-1}(1/(4f))$ for self-dual codes. Both results hold for the pure and bordered forms.

\end{abstract}

\maketitle

{\em Keywords.} Double circulant codes, cyclotomy, self-dual codes, LCD codes, hulls.

{\em AMS (2020) Math. Sc. Cl.} 94B05, 15B05, 11T22.

\section{Introduction}

Double circulant codes have been studied since the sixties \cite{K,SP}. In the pure form a generator matrix consists of an identity matrix followed by a circulant matrix $R$. In the bordered form a row and a column are adjoined to $R$ and the order of the identity matrix is increased by one. Both forms have been used in the construction of self-dual codes \cite{B1,HYS}. After a suitable permutation of the coordinates, a pure double circulant code is quasi-cyclic of index two.

A classical way of choosing $R$ is to use the quadratic residues modulo an odd prime $p$. Numbering the entries of the first row from $0$ to $p-1$, we assign one value to the nonzero squares and another to the nonsquares. Together with the entry in position zero, these two values determine $R$. Gaborit \cite{G} studied this construction over finite fields. For results on the weights and the minimum distance of codes related to quadratic residues, see \cite{H,HV}. Other choices of the two sets of positions lead to duadic double circulant codes \cite{HK}.

The generalization of quadratic residue codes to higher power residues has been considered for cyclic codes \cite{CG}. In the case of double circulant codes, Zhang and Ge \cite{Z}, Yan et al. \cite{Y} and Jiang et al. \cite{J} studied self-dual codes from fourth, sixth and eighth power residues, respectively. Shi et al. \cite{SBS} determined the parameters giving self-dual or LCD codes in the cubic case. The minimum distance of a class of cubic residue pure double circulant codes was studied in \cite{SBOS}.

One of the questions raised in \cite{SBS} concerns the extension of the cubic construction to higher orders. Write $p=ef+1$. For $e=3$, $-1$ is always a cube, whence $R$ is symmetric. Over $\F_2$ it suffices in this case to square $R$ in order to calculate $RR^T$. For even $e$ and odd $f$, however, transposition interchanges the classes with subscripts $s$ and $s+e/2$, whereas squaring permutes the classes according to the class containing $2$. We shall see how these two permutations enter the enumeration of the codes.

The hull of a linear code is its intersection with its dual. A code with trivial hull is called a linear complementary dual (LCD) code \cite{M}. For a code of rate one half, the hull has the same dimension as the code precisely when the latter is self-dual. The distribution of hull dimensions was studied by Sendrier \cite{S}. An application of LCD codes to Boolean masking was given in \cite{CaG}. Since the binary double circulant codes considered here are equivalent to their duals \cite{BGH}, our LCD codes are also formally self-dual.

The hull dimension of one-generator quasi-cyclic codes was studied in \cite{AGK}. Aliabadi et al. \cite{AKZ} enumerated double circulant codes with a prescribed hull dimension. In our case the first row of $R$ is constant on each cyclotomic class of order $e$. For $f=1$ all binary circulants of order $p$ occur. For $f>1$ only $2^{e+1}$ of the $2^p$ circulants occur, and the enumeration has to take this restriction into account.

In the present paper we give conditions for self-duality over finite fields in terms of the cyclotomic numbers of order $e$, the intersection numbers of the cyclotomic association scheme \cite{GJ,D,St}. Over $\F_2$ we enumerate the codes with a prescribed hull dimension without evaluating these numbers. There are equally many pure and bordered self-dual codes and three times as many bordered LCD codes as pure LCD codes. For $e$ an odd prime or $e=4$, we give explicit conditions on the entries of $R$ and the border parameter for self-duality and LCDness. In particular, we recover the pure LCD codes of \cite{SBS} and complete the list in the bordered case (Remark~\ref{cube}).

We also consider the minimum distance for fixed $f$ and increasing $p$. Alahmadi et al.~\cite{AOS} obtained a modified Gilbert--Varshamov bound for self-dual double circulant codes under Artin's conjecture. In our case, the numbers of pure and bordered LCD codes are asymptotic to $2^e$ and $3\cdot2^e$, respectively, on a set of relative density one among the primes $p\equiv1\pmod f$. For odd $f$, there are asymptotically $2^{e/2}$ self-dual codes of each form. By counting the codes containing a given word of small weight and applying the weight estimate for balanced codes in \cite{FL}, we obtain the lower bounds $H_2^{-1}(1/(2f))$ and $H_2^{-1}(1/(4f))$ on the asymptotic relative minimum distance of LCD codes and self-dual codes, respectively, the latter for odd $f$. In particular, for $f=1$, we recover the binary bound of \cite{AOS} without assuming Artin's primitive root conjecture.

The material is arranged as follows. The next section is preliminary. Section 3 (resp. Section 4) studies self-dual (resp. LCD ) codes. Section 5 concludes the article.

\section{Preliminary}\label{Pre}

Let $\F_q$ denote the finite field with $q$ elements. For any vector ${\bf v}=(v_1,\ldots,v_n)\in\F_q^n$, the support and the Hamming weight of ${\bf v}$ are defined by
\[\Supp({\bf v})=\{1\leq i\leq n:v_i\neq 0\},~w_H({\bf v})=|\Supp({\bf v})|,\]
respectively. An $[n,k,d]$ linear code $C$ over $\F_q$ is a $k$-dimensional subspace of $\F_q^n$ with minimum distance $d=\min\{w_H({\bf c}):{\bf 0}\neq{\bf c}\in C\}$. The dual code of $C$ is defined by
\[C^\perp=\{{\bf x}\in\F_q^n:({\bf x},{\bf c})=0\text{ for all }{\bf c}\in C\},\]
where $({\bf x},{\bf c})=\sum_{i=1}^n x_ic_i$. The code $C$ is called self-dual if $C=C^\perp$ and linear complementary dual (LCD) if $C\cap C^\perp=\{{\bf 0}\}$. We denote the hull of $C$ by $\Hull(C)=C\cap C^\perp$.

\begin{lem}[\cite{GJG,M}]\label{lemLCD}
Let $G$ be a generator matrix of an $[n,k,d]$ linear code $C$ over $\F_q$. Then $\dim\Hull(C)=k-\rank(GG^T)$. In particular, $C$ is LCD if and only if $\rank(GG^T)=k$. If $n=2k$, then $C$ is self-dual if and only if $GG^T={\bf 0}$.
\end{lem}

\begin{definition}\label{defDC}
Let $a\in\F_q$ and $R$ be a circulant matrix of order $p$ over $\F_q$ with first row $(r_1,r_2,\ldots,r_p)$. Each successive row of $R$ is obtained by a cyclic shift of the preceding row one place to the right. The codes with generator matrices
\[P_p(R)=(I_p,R),~ B_p(a,R)=\left(I_{p+1},\begin{pmatrix}a&{\bf h}\\-{\bf h}^T&R\end{pmatrix}\right)\]
are called a pure double circulant code and a bordered double circulant code, respectively, where $I_p$ is the identity matrix of order $p$ and ${\bf h}=(1,\ldots,1)\in\F_q^p$. We denote the $p\times p$ all-one matrix by $J_p={\bf h}^T{\bf h}$.
\end{definition}

\begin{definition}[\cite{GJ,St}]\label{defcyclo}
Let $p=ef+1$ be an odd prime and $b$ be a primitive root modulo $p$. The cyclotomic classes of order $e$ in $\F_p$ are $C_s=b^s\langle b^e\rangle$, $0\leq s\leq e-1$. For $0\leq s,t\leq e-1$, the cyclotomic number $(s,t)$ of order $e$ is the number of elements $x\in C_s$ such that $x+1\in C_t$.
\end{definition}

Let ${\bf m}=(m_0,m_1,\ldots,m_e)\in\F_q^{e+1}$. We define a $p\times p$ matrix $C_p({\bf m})$ over $\F_q$ by
\begin{equation}\label{Cp}
C_p({\bf m})_{ij}=\begin{cases}m_0,&i=j,\\m_{s+1},&(j-i)\bmod p\in C_s,\end{cases}
\end{equation}
where $1\leq i,j\leq p$. Since the entries depend only on $j-i$ modulo $p$, $C_p({\bf m})$ is circulant. For $0\leq i\leq e$, let $A_i$ be the matrix obtained from \eqref{Cp} by taking $m_i=1$ and $m_j=0$ for $j\neq i$. Then $A_0=I_p$ and
\[R=C_p({\bf m})=\sum_{i=0}^e m_iA_i,~J_p=\sum_{i=0}^e A_i.\]
The subscripts of $C_s$ and the arguments of $(s,t)$ are taken modulo $e$. For $A_1,\ldots,A_e$ and $m_1,\ldots,m_e$, the subscripts are also taken modulo $e$.
Since $-1=b^{ef/2}$, we have $-1\in C_\varepsilon$, where $\varepsilon=0$ if $f$ is even and $\varepsilon=e/2$ if $f$ is odd.

\begin{lem}\label{prod}
For $1\leq s,t\leq e$, we have $A_s^T=A_{s+\varepsilon}$ and
\begin{equation}\label{AA}
A_sA_t^T=f\delta_{st}A_0+\sum_{u=1}^e(t-u,s-u)A_u,
\end{equation}
where $\delta_{st}=1$ if $s=t$ and $\delta_{st}=0$ otherwise.
\end{lem}
\begin{proof}
By \eqref{Cp}, $(A_s^T)_{ij}=1$ if and only if $i-j\in C_{s-1}$, that is to say, $j-i\in C_{s-1+\varepsilon}$. Hence $A_s^T=A_{s+\varepsilon}$.

Since $A_sA_t^T$ is circulant, it suffices to calculate its first row. The inner product of the first row of $A_s$ and the $j$-th row of $A_t$ is the number of positions where both rows have a one, counted in $\F_q$. Thus
\[(A_sA_t^T)_{1j}=|(1+C_{s-1})\cap(j+C_{t-1})|=|C_{s-1}\cap(j-1+C_{t-1})|.\]
For $j=1$ the two classes coincide if $s=t$ and are disjoint otherwise. For $j\neq1$, let $j-1\in C_{u-1}$. Multiplication by $(j-1)^{-1}\in C_{1-u}$ gives
\[(A_sA_t^T)_{1j}=|C_{s-u}\cap(1+C_{t-u})|=(t-u,s-u).\]
The last equality follows by counting the elements $x\in C_{t-u}$ for which $1+x\in C_{s-u}$. This completes the proof.
\end{proof}

\begin{definition}\label{defpower}
The codes with generator matrices
\[P_p({\bf m}):=P_p\left(\sum_{i=0}^e m_iA_i\right),~ B_p(a,{\bf m}):=B_p\left(a,\sum_{i=0}^e m_iA_i\right)\]
are called an $e$-th power residue pure double circulant code and an $e$-th power residue bordered double circulant code, respectively.
\end{definition}

If $(I_p,R)$ and $(I_p,R')$ generate the same code, then ${\bf u}R={\bf u}R'$ for all ${\bf u}\in\F_q^p$, whence $R=R'$. The same argument holds for the bordered form. Since $A_0,\ldots,A_e$ have disjoint nonempty supports, distinct vectors ${\bf m}$ give distinct circulant matrices. Thus, over $\F_2$, we obtain $2^{e+1}$ distinct pure codes and $2^{e+2}$ distinct bordered codes, some of which may be equivalent.

For the following lemma we only assume that $p>1$ is odd.

\begin{lem}\label{circulant}
	Let $R$ be a binary circulant matrix of odd order $p$ with first row $(r_1,\ldots,r_p)$ and put $r(x)=\sum_{i=1}^p r_ix^{i-1}$. Let $N$ denote the number of elements $\lambda$ in the algebraic closure $\overline{\F}_2$ of $\F_2$ such that
	\[\lambda^p=1,~ \lambda\neq1,~ r(\lambda)r(\lambda^{-1})=1.\]
	Let $C$ and $C'$ be the codes with generator matrices $P_p(R)$ and $B_p(a,R)$, respectively. Then
	\[\dim\Hull(C)=N+r(1),~ \dim\Hull(C')=\begin{cases}N+2,&a=r(1)=0,\\N,&\text{otherwise}.\end{cases}\]
	In the first formula, $r(1)$ is taken as an integer.
\end{lem}

\begin{proof}
	Let $J$ be the circulant matrix with first row $(0,1,0,\ldots,0)$. Then $R=r(J)$ and $R^T=r(J^{-1})$, since $J^T=J^{-1}$. As $p$ is odd, the polynomial $x^p-1$ has $p$ distinct roots in $\overline{\F}_2$. For each root $\lambda$, put ${\bf v}_\lambda=(1,\lambda,\ldots,\lambda^{p-1})^T$. Since $J{\bf v}_\lambda=\lambda{\bf v}_\lambda$, we have
	\[(I_p+RR^T){\bf v}_\lambda=(1+r(\lambda)r(\lambda^{-1})){\bf v}_\lambda.\]
	By the Vandermonde determinant, the $p$ vectors ${\bf v}_\lambda$ are linearly independent. Among the eigenvalues corresponding to $\lambda\neq1$, exactly $N$ are zero. For $\lambda=1$, the corresponding eigenvalue is $1+r(1)^2=1+r(1)$, which is zero if and only if $r(1)=1$. Hence
	$\rank(I_p+RR^T)=p-N-r(1).$
	Since the rank is unchanged by an extension of the ground field, the first assertion follows from Lemma~\ref{lemLCD}.
	
	We next consider the bordered form. Since $R{\bf h}^T=r(1){\bf h}^T$ and ${\bf h}{\bf h}^T=p=1$ in $\F_2$, we have
	\[B_p(a,R)B_p(a,R)^T=\begin{pmatrix}a&(a+r(1)){\bf h}\\(a+r(1)){\bf h}^T&I_p+J_p+RR^T\end{pmatrix}.\]
	For $\lambda\neq1$, we have ${\bf h}{\bf v}_\lambda=1+\lambda+\cdots+\lambda^{p-1}=0$ and hence $J_p{\bf v}_\lambda={\bf 0}^T$. It follows that $(0,{\bf v}_\lambda^T)^T$ is an eigenvector of the above matrix with eigenvalue $1+r(\lambda)r(\lambda^{-1})$. These $p-1$ vectors, together with $(1,{\bf 0})^T$ and $(0,{\bf h})^T$, form a basis of $\overline{\F}_2^{p+1}$.
	
	Since $J_p{\bf h}^T={\bf h}^T$ and $RR^T{\bf h}^T=r(1)^2{\bf h}^T$, the subspace spanned by the latter two vectors is invariant, and the corresponding matrix is
	$\begin{pmatrix}a&a+r(1)\\a+r(1)&r(1)\end{pmatrix}.$
	If $a=r(1)=0$, this matrix has rank zero. Otherwise, its determinant is $ar(1)+a+r(1)=1$, and hence it has rank two. Therefore,
	\[\rank(B_p(a,R)B_p(a,R)^T)=\begin{cases}p-1-N,&a=r(1)=0,\\p+1-N,&\text{otherwise}.\end{cases}\]
	As $\dim C'=p+1$, the second assertion follows from Lemma~\ref{lemLCD}.
\end{proof}
Let $p=ef+1$ be an odd prime and let $\zeta$ be a primitive $p$-th root of unity in $\overline{\F}_2$. For $0\leq s\leq e-1$, put
$q_s(x)=\sum_{j\in C_s}x^j,~ \eta_s=q_s(\zeta),$
where the elements of $C_s$ are regarded as integers between $1$ and $p-1$. Let $2\in C_\kappa$. Since $jC_s=C_{s+t}$ for $j\in C_t$ and $2C_s=C_{s+\kappa}$, we have
\begin{equation}\label{period}
	q_s(\zeta^j)=\eta_{s+t},~ \sum_{s=0}^{e-1}\eta_s=1,~ \eta_s^2=\eta_{s+\kappa},
\end{equation}
where the second equality follows from $\sum_{j=1}^{p-1}\zeta^j=-1=1$ in characteristic two.

Let $\ell$ be the least positive integer such that $2^\ell\in C_0$. Since $2^i\in C_{i\kappa}$, $\ell$ is the order of $\kappa$ in the additive group $\Z_e$. In particular, $\ell\mid e$. By \eqref{period}, we have $\eta_s^{2^\ell}=\eta_{s+\ell\kappa}=\eta_s$ and hence $\eta_s\in\F_{2^\ell}$ for all $s$. On the other hand, $\ell$ is the order of $2C_0$ in the quotient group $\F_p^*/C_0$. Since $\F_p^*$ is cyclic and $|C_0|=f$, we have
\[\ell=\frac{|\langle2\rangle|}{|\langle2\rangle\cap C_0|}=\frac{\ord_p(2)}{\gcd(\ord_p(2),f)},\]
where $\ord_p(2)$ denotes the multiplicative order of $2$ modulo $p$.

For $R=C_p({\bf m})$ over $\F_2$, the polynomial corresponding to the first row of $R$ is given by
$r(x)=m_0+\sum_{s=0}^{e-1}m_{s+1}q_s(x).$
Since $q_s(1)=f$ and $q_s(\zeta^j)=\eta_{s+t}$ for $j\in C_t$, we obtain
\begin{equation}\label{rho}
	\tau:=r(1)=m_0+f\sum_{i=1}^e m_i,~ \rho_t:=r(\zeta^j)=m_0+\sum_{s=0}^{e-1}m_{s+1}\eta_{s+t}.
\end{equation}
Thus $\tau\in\F_2$ and $\rho_t\in\F_{2^\ell}$. Moreover, by \eqref{period}, we have $\rho_{t+\kappa}=\rho_t^2$. Since $-1\in C_\varepsilon$, for $j\in C_t$ we have $-j\in C_{t+\varepsilon}$ and hence
$r(\zeta^j)r(\zeta^{-j})=\rho_t\rho_{t+\varepsilon}.$
We denote by $\nu({\bf m})$ the number of integers $t$, $0\leq t\leq e-1$, such that $\rho_t\rho_{t+\varepsilon}=1$.

\begin{lem}\label{hulls}
Let $C$ and $C'$ be the binary codes with generator matrices $P_p({\bf m})$ and $B_p(a,{\bf m})$, respectively. Then
\begin{equation}\label{dim}
\dim\Hull(C)=f\nu({\bf m})+\tau,~ \dim\Hull(C')=\begin{cases}f\nu({\bf m})+2,&a=\tau=0,\\f\nu({\bf m}),&\text{otherwise}.\end{cases}
\end{equation}
\end{lem}
\begin{proof}
For $j\in C_t$ the product $r(\zeta^j)r(\zeta^{-j})$ is equal to $\rho_t\rho_{t+\varepsilon}$. Each index counted by $\nu({\bf m})$ therefore contributes $f$ distinct roots to $N$ in Lemma~\ref{circulant}. Substituting $N=f\nu({\bf m})$ and $r(1)=\tau$ gives the proof.
\end{proof}

For the enumeration we need to determine which of the values in \eqref{rho} can be chosen independently. Let $\Tr(x)=\sum_{i=0}^{\ell-1}x^{2^i}$ be the trace from $\F_{2^\ell}$ to $\F_2$.

\begin{lem}\label{inverse}
	For any $\tau\in\F_2$ and $\rho_0,\rho_1,\ldots,\rho_{e/\ell-1}\in\F_{2^\ell}$, there is a unique vector ${\bf m}$ satisfying \eqref{rho}, given by
	\begin{equation}\label{recover}
		m_0=\tau+f\sum_{u=0}^{e/\ell-1}\Tr(\rho_u),~
		m_{s+1}=\tau+\sum_{u=0}^{e/\ell-1}\Tr(\rho_u\eta_{s+u+\varepsilon}),
	\end{equation}
	where $0\leq s\leq e-1$ and the remaining $\rho_t$ are determined by $\rho_{t+\kappa}=\rho_t^2$.
\end{lem}
\begin{proof}
	Let $r(x)=\sum_{i=0}^{p-1}r_{i+1}x^i$. For $0\leq j\leq p-1$, we have
	\[\sum_{k=0}^{p-1}r(\zeta^k)\zeta^{-jk}
	=\sum_{i=0}^{p-1}r_{i+1}\sum_{k=0}^{p-1}\zeta^{(i-j)k}
	=r_{j+1},\]
	where the inner sum equals $1$ if $i=j$ and $0$ otherwise. If $j=0$, then $\sum_{k\in C_t}r(\zeta^k)=f\rho_t$. If $j\in C_s$, then $-jC_t=C_{s+t+\varepsilon}$, so $\sum_{k\in C_t}\zeta^{-jk}=\eta_{s+t+\varepsilon}$ and $\sum_{k\in C_t}r(\zeta^k)\zeta^{-jk}=\rho_t\eta_{s+t+\varepsilon}$. Since $r(1)=\tau$, $r_1=m_0$ and $r_{j+1}=m_{s+1}$ for $j\in C_s$, we obtain
	$m_0=\tau+f\sum_{t=0}^{e-1}\rho_t$, $
	m_{s+1}=\tau+\sum_{t=0}^{e-1}\rho_t\eta_{s+t+\varepsilon}.$
	Since $\kappa$ has order $\ell$ in $\Z_e$, each $t$ can be written uniquely as $t\equiv u+i\kappa\pmod e$, where $0\leq u<e/\ell$ and $0\leq i<\ell$. By \eqref{period} and \eqref{rho}, we have $\rho_{u+i\kappa}=\rho_u^{2^i}$ and $\eta_{s+u+i\kappa+\varepsilon}=\eta_{s+u+\varepsilon}^{2^i}$. Thus ${\bf m}$ can be uniquely recovered from $(\tau,\rho_0,\ldots,\rho_{e/\ell-1})$. Since both sets have cardinality $2^{e+1}$, every such tuple corresponds to exactly one vector ${\bf m}$. 
\end{proof}

\begin{rem}\label{normal}
	In Lemma~\ref{inverse}, the integers $0,1,\ldots,e/\ell-1$ may be replaced by any set of coset representatives of $\langle\kappa\rangle$ in $\Z_e$. If $\ell=e$, then, since $\sum_{s=0}^{e-1}\eta_s=1$, we have $\rho_0=\sum_{s=0}^{e-1}(m_0+m_{s+1})\eta_s$. By Lemma~\ref{inverse}, $\rho_0$ runs through $\F_{2^e}$ as ${\bf m}$ varies. Thus $\eta_0,\ldots,\eta_{e-1}$ form a basis of $\F_{2^e}$ over $\F_2$. Moreover, since $\eta_s^2=\eta_{s+\kappa}$ and $\kappa$ generates $\Z_e$, this basis consists of the conjugates of $\eta_0$ and is therefore a normal basis.
\end{rem}

We now count the codes with a given hull dimension.

\begin{theorem}\label{number}
	Let $p=ef+1$ be an odd prime. The numbers of binary $e$-th power residue pure and bordered double circulant codes with hull dimension $h$ are the coefficients of $z^h$ in $(1+z)F(z)$ and $(3+z^2)F(z)$, respectively, where
	\begin{equation}\label{enumerator}
		F(z)=\begin{cases}
			(2^\ell-1+z^{f\ell})^{e/\ell},&f\text{ even},\\[2pt]
			(2^\ell-2^{\ell/2}-1+(2^{\ell/2}+1)z^{f\ell})^{e/\ell},&f\text{ odd},~\ell\text{ even},\\[2pt]
			(4^\ell-2^\ell+1+(2^\ell-1)z^{2f\ell})^{e/(2\ell)},&f\text{ odd},~\ell\text{ odd}.
		\end{cases}
	\end{equation}
\end{theorem}
\begin{proof}
	For a fixed $\tau\in\F_2$, we count the vectors ${\bf m}$ according to $f\nu({\bf m})$. Since $\rho_{t+\kappa}\rho_{t+\varepsilon+\kappa}=(\rho_t\rho_{t+\varepsilon})^2$, the indices $t$ satisfying $\rho_t\rho_{t+\varepsilon}=1$ form a union of cosets of $\langle\kappa\rangle$. By Lemma~\ref{inverse}, the values of $\rho_t$ corresponding to the coset representatives can be chosen independently in $\F_{2^\ell}$. We distinguish the following three cases.
	
	{\bf Case 1.} $f$ is even. In this case $\varepsilon=0$, and hence $\rho_t\rho_{t+\varepsilon}=1$ if and only if $\rho_t=1$. For each coset, exactly one choice of $\rho_t$ contributes $\ell$ to $\nu({\bf m})$, while the remaining $2^\ell-1$ choices contribute zero. Since there are $e/\ell$ cosets, the sum of $z^{f\nu({\bf m})}$ over all ${\bf m}$ with $r(1)=\tau$ is $(2^\ell-1+z^{f\ell})^{e/\ell}$.
	
	{\bf Case 2.} $f$ is odd and $\ell$ is even. Since $\kappa$ has order $\ell$ in $\Z_e$, we have $(\ell/2)\kappa=\varepsilon=e/2$. Hence $\rho_{t+\varepsilon}=\rho_t^{2^{\ell/2}}$, and the equality $\rho_t\rho_{t+\varepsilon}=1$ is equivalent to $\rho_t^{2^{\ell/2}+1}=1$. Since $\F_{2^\ell}^*$ is cyclic and $2^{\ell/2}+1$ divides $2^\ell-1$, this equation has exactly $2^{\ell/2}+1$ solutions. Each of these solutions contributes $\ell$ to $\nu({\bf m})$, while the remaining $2^\ell-2^{\ell/2}-1$ elements contribute zero. Thus each coset contributes a factor $2^\ell-2^{\ell/2}-1+(2^{\ell/2}+1)z^{f\ell}$.
	
	{\bf Case 3.} Both $f$ and $\ell$ are odd. Since $\varepsilon$ has order two and $\langle\kappa\rangle$ has odd order, we have $\varepsilon\notin\langle\kappa\rangle$. Thus the cosets of $\langle\kappa\rangle$ form $e/(2\ell)$ pairs under translation by $\varepsilon$. For each pair, we take $t$ and $t+\varepsilon$ as its representatives. Among the $4^\ell$ choices for $(\rho_t,\rho_{t+\varepsilon})$, exactly $2^\ell-1$ satisfy $\rho_t\rho_{t+\varepsilon}=1$, since $\rho_t$ can be any nonzero element of $\F_{2^\ell}$ and $\rho_{t+\varepsilon}=\rho_t^{-1}$. In this case all $2\ell$ indices in the pair contribute to $\nu({\bf m})$, and otherwise none does. Thus each pair contributes a factor $4^\ell-2^\ell+1+(2^\ell-1)z^{2f\ell}$.
	
	Multiplying the corresponding factors, we obtain $\sum_{{\bf m}:r(1)=\tau}z^{f\nu({\bf m})}=F(z)$, independently of $\tau$. For the pure form, the hull dimension is $f\nu({\bf m})+\tau$. For the bordered form, it is $f\nu({\bf m})+2$ if $a=\tau=0$ and $f\nu({\bf m})$ otherwise. Summing over $\tau\in\F_2$ and $(a,\tau)\in\F_2^2$, respectively, we obtain $(1+z)F(z)$ and $(3+z^2)F(z)$. This completes the proof.
\end{proof}

\begin{rem}
	The proof of Theorem~\ref{number} also allows us to determine all the codes with a given hull dimension. In Case 2, for example, a pure code has hull dimension $jf\ell+\tau$ if and only if $\rho_t^{2^{\ell/2}+1}=1$ for exactly $j$ of the $e/\ell$ coset representatives $t$. By Lemma~\ref{inverse}, each such choice determines a unique vector ${\bf m}$. The other cases and the bordered codes can be treated similarly.
\end{rem}

\section{Self-dual codes}\label{SD}

We now consider self-dual codes over an arbitrary finite field $\F_q$. Throughout the following two theorems, the cyclotomic numbers are regarded as elements of $\F_q$.

\begin{theorem}\label{pure}
	Let $p=ef+1$ be an odd prime. An $e$-th power residue pure double circulant code with generator matrix $P_p({\bf m})$ is self-dual over $\F_q$ if and only if
	\[D_0({\bf m})=-1,~D_1({\bf m})=\cdots=D_e({\bf m})=0,\]
	where $D_0({\bf m})=m_0^2+f\sum_{i=1}^e m_i^2$ and, for $1\leq u\leq e$,
	\begin{equation}\label{Du}
		D_u({\bf m})=m_0(m_u+m_{u-\varepsilon})+\sum_{i,j=1}^e(j-u,i-u)m_im_j.
	\end{equation}
	Here $(j-u,i-u)$ denotes a cyclotomic number of order $e$, and $m_{u-\varepsilon}$ stands for $m_e$ when $u=\varepsilon$.
\end{theorem}
\begin{proof}
	Let $P_p({\bf m})=(I_p,R)$, where $R=\sum_{i=0}^e m_iA_i$. Since $A_0=I_p$, we have
	\[RR^T=m_0^2A_0+m_0\sum_{i=1}^e m_i(A_i+A_i^T)+\sum_{i,j=1}^e m_im_jA_iA_j^T.\]
	Since $A_i^T=A_{i+\varepsilon}$, the middle term can be written as $m_0\sum_{i=1}^e(m_i+m_{i-\varepsilon})A_i$. By Lemma~\ref{prod}, the coefficients of $A_0$ and $A_u$ $(1\leq u\leq e)$ in the last sum are $f\sum_{i=1}^e m_i^2$ and $\sum_{i,j=1}^e(j-u,i-u)m_im_j$, respectively. Hence $RR^T=\sum_{i=0}^e D_i({\bf m})A_i$.
	
	By Lemma~\ref{lemLCD}, the code is self-dual if and only if $I_p+RR^T={\bf 0}$. Since $A_0=I_p$ and the matrices $A_0,\ldots,A_e$ have pairwise disjoint nonempty supports, the assertion follows.
\end{proof}

\begin{theorem}\label{bordered}
	Let $p=ef+1$ be an odd prime. An $e$-th power residue bordered double circulant code with generator matrix $B_p(a,{\bf m})$ is self-dual over $\F_q$ if and only if
	\[a^2+p=-1,~a=m_0+f\sum_{i=1}^e m_i,~D_0({\bf m})=-2,~D_1({\bf m})=\cdots=D_e({\bf m})=-1,\]
	where $D_i({\bf m})$, $0\leq i\leq e$, are given in Theorem~\ref{pure}.
\end{theorem}
\begin{proof}
	Since each row of $R$ has sum $m_0+f\sum_{i=1}^e m_i$, we have
	\[B_p(a,{\bf m})B_p(a,{\bf m})^T
	=\begin{pmatrix}
		1+a^2+p&S{\bf h}\\
		S{\bf h}^T&I_p+J_p+RR^T
	\end{pmatrix},\]
where $S=-a+m_0+f\sum_{i=1}^e m_i$. By the proof of Theorem~\ref{pure} and the equality $J_p=\sum_{i=0}^e A_i$, we have
\[I_p+J_p+RR^T=(2+D_0({\bf m}))A_0+\sum_{i=1}^e(1+D_i({\bf m}))A_i.\]
Since $A_0,\ldots,A_e$ are linearly independent, this block is zero if and only if $D_0({\bf m})=-2$ and $D_i({\bf m})=-1$ for $1\leq i\leq e$. Together with $1+a^2+p=0$ and $S=0$, the assertion follows from Lemma~\ref{lemLCD}.
\end{proof}

When $e=3$, $f$ is even and hence $\varepsilon=0$. In this case the first term of $D_u({\bf m})$ becomes $2m_0m_u$, and Theorems~\ref{pure} and~\ref{bordered} reduce to \cite[Theorems 3.1 and 3.2]{SBS}, respectively. In the sequel, we consider codes over $\F_2$.

\begin{theorem}\label{noexist}
	Let $p=ef+1$ be an odd prime. If $f$ is even, then over $\F_2$ the code generated by $P_p({\bf m})$ is self-dual if and only if ${\bf m}=(1,0,\ldots,0)$, and the code generated by $B_p(a,{\bf m})$ is self-dual if and only if $a=0$ and ${\bf m}=(0,1,\ldots,1)$.
\end{theorem}
\begin{proof}
	Since $f$ is even, $-1\in C_0$ and hence $R^T=R$. Let $J$ be the circulant matrix defined in the proof of Lemma~\ref{circulant}. Then $A_i=\sum_{j\in C_{i-1}}J^j$ for $1\leq i\leq e$. Since the powers of $J$ commute and $2C_{i-1}=C_{i-1+\kappa}$, over $\F_2$ we have $A_i^2=\sum_{j\in C_{i-1}}J^{2j}=A_{i+\kappa}$. It follows that
	\[RR^T=R^2=m_0I_p+\sum_{i=1}^e m_iA_{i+\kappa}.\]
	Since adding $\kappa$ permutes the indices $1,\ldots,e$ and the matrices $A_0,\ldots,A_e$ are linearly independent, $RR^T=I_p$ if and only if $m_0=1$ and $m_1=\cdots=m_e=0$. For the bordered form, Theorem~\ref{bordered} gives $a=0$ and $RR^T=I_p+J_p=\sum_{i=1}^e A_i$. Comparing coefficients, we obtain $m_0=0$ and $m_1=\cdots=m_e=1$. The row sum of $R$ is then $ef=0$ in $\F_2$, so all the conditions of Theorem~\ref{bordered} are satisfied.
\end{proof}

Since $ef=p-1$ is even, Theorem~\ref{noexist} applies whenever $e$ is odd.

\begin{theorem}\label{SDcount}
	Let $p=ef+1$ be an odd prime. There are equally many binary $e$-th power residue pure and bordered double circulant self-dual codes. The number of such codes in each form is
	\begin{itemize}
		\item $1$ if $f$ is even,
		\item $(2^{\ell/2}+1)^{e/\ell}$ if $f$ is odd and $\ell$ is even,
		\item $(2^\ell-1)^{e/(2\ell)}$ if both $f$ and $\ell$ are odd.
	\end{itemize}
	In particular, there is more than one self-dual code of each form if and only if $f$ is odd and $2\notin C_0$.
\end{theorem}
\begin{proof}
	Since $f\nu({\bf m})\leq p-1$, it follows from \eqref{dim} that a pure code is self-dual if and only if $\nu({\bf m})=e$ and $\tau=1$. Similarly, a bordered code is self-dual if and only if $\nu({\bf m})=e$ and $a=\tau=0$.
	
	Replacing $m_i$ by $1+m_i$ for $0\leq i\leq e$ amounts to replacing $R$ by $R+J_p$. The corresponding polynomial is $r(x)+1+x+\cdots+x^{p-1}$. Since $p$ is odd and $\sum_{k=0}^{p-1}\zeta^{jk}=0$ for $1\leq j\leq p-1$, this replacement changes $\tau$ into $1+\tau$ without changing any of the $\rho_t$. Thus the self-dual codes of the two forms are in one-to-one correspondence.
	
	For each fixed $\tau$, the number of vectors ${\bf m}$ with $\nu({\bf m})=e$ is the coefficient of $z^{ef}$ in $F(z)$. Since $F(z)$ has degree $ef$, the required numbers are its leading coefficients in the three cases of Theorem~\ref{number}.
	
	Note that $R=I_p$ always gives a pure self-dual code, and the corresponding bordered self-dual code has $a=0$ and $R=I_p+J_p$. The number of self-dual codes in either form exceeds one precisely when $f$ is odd and $\ell>1$, or equivalently, when $f$ is odd and $2\notin C_0$.
\end{proof}

When $f=1$, a circulant permutation matrix $R\ne I_p$ also gives a pure double circulant self-dual code of minimum distance two. We next determine when a self-dual code of minimum distance at least four exists.

\begin{cor}\label{distance}
	Let $p=ef+1$ be an odd prime. There exists a binary $e$-th power residue pure double circulant self-dual code of minimum distance at least four if and only if $f$ is odd, $2\notin C_0$ and either $f>1$ or $p\geq11$.
\end{cor}
\begin{proof}
	Since $RR^T=I_p$, both halves of any nonzero codeword $({\bf u},{\bf u}R)$ are nonzero. Such a codeword has weight two if and only if ${\bf u}$ has weight one and the corresponding row of $R$ has weight one. As $R$ is circulant, all its rows have the same weight. Moreover, every codeword of a binary self-dual code has even weight. Thus the minimum distance is at least four if and only if the first row of $R$ has weight greater than one.
	
	{\bf Case 1.} $f>1$. The first row of $R$ has weight $m_0+fw_H(m_1,\ldots,m_e)$, which is equal to one only when ${\bf m}=(1,0,\ldots,0)$. By Theorem~\ref{SDcount}, a self-dual code other than the one corresponding to this vector exists if and only if $f$ is odd and $2\notin C_0$.
	
	{\bf Case 2.} $f=1$. In this case $e=p-1$, $C_0=\{1\}$ and $\ell=\ord_p(2)$. The matrices of row weight one are precisely $I_p,J,\ldots,J^{p-1}$, all of which give self-dual codes of minimum distance two. For $p=3,5,7$, we have $\ell=2,4,3$, respectively. By Theorem~\ref{SDcount}, there are exactly $p$ self-dual codes in each of these cases.
	
	Now suppose that $p\geq11$. If $\ell$ is even, then $2^{\ell/2}$ has order two modulo $p$, so $p\mid 2^{\ell/2}+1$. If $\ell$ is odd, then $p\mid 2^\ell-1$. It follows from Theorem~\ref{SDcount} that the number of self-dual codes is at least $p^2$ unless $\ell=p-1$ in the even case or $2\ell=p-1$ in the odd case. In these two cases, the numbers of self-dual codes are $2^{(p-1)/2}+1$ and $2^{(p-1)/2}-1$, respectively, both greater than $p$ for $p\geq11$. Hence there is a self-dual code whose circulant matrix has row weight greater than one. 
\end{proof}

We next consider the asymptotic behaviour of the number and the minimum distance of self-dual codes. Let $H_2$ denote the binary entropy function and $H_2^{-1}$ its inverse on $[0,1/2]$.

\begin{theorem}\label{SDasymp}
	Let $p=ef+1$ run through odd primes.
	\begin{enumerate}
		\item Fix $e$. If $e$ is odd, the proportions of self-dual codes among the binary $e$-th power residue pure and bordered double circulant codes are $2^{-e-1}$ and $2^{-e-2}$, respectively. If $e$ is even, neither proportion has a limit.
		\item Fix $f$. For even $f$, the unique pure and bordered self-dual codes have minimum distances two and four, respectively. For odd $f$, the number of self-dual codes of either form is asymptotic to $2^{e/2}$ on a set of relative density one among the primes $p\equiv1\pmod f$. For $f=1$, this estimate holds along all odd primes.
		\item For fixed odd $f$ and $0<\delta<H_2^{-1}(1/(4f))$, the proportion of self-dual codes of either form with relative minimum distance greater than $\delta$ tends to one along the same set of relative density one. In particular, both forms give infinite families of rate $1/2$ with asymptotic relative minimum distance at least $H_2^{-1}(1/(4f))$.
	\end{enumerate}
\end{theorem}
\begin{proof}
	For even $f$, the right halves of the generator matrices in Theorem~\ref{noexist} are $I_p$ and $I_{p+1}+J_{p+1}$. In the bordered case the second half of a word equals the first half if the latter has even weight, and is its complement otherwise. The minimum distances are therefore two and four. This also settles the case of odd $e$, since then $f$ is even.
	
	Fix an even $e$. For $p\equiv1\pmod{2e}$ there is just one self-dual code of each form. By Theorem~\ref{SDcount}, it suffices to find infinitely many primes $p\equiv e+1\pmod{2e}$ with $2\notin C_0$.
	
	Let $\xi$ be a primitive complex $2e$-th root of unity, $K=\mathbb Q(\xi)$ and $L=K(2^{1/e})$. For $e=2$, $\sqrt2\notin\mathbb Q(\sqrt{-1})$. For $e>2$, $X^e-2$ is irreducible by Eisenstein's criterion \cite[Proposition 13, Section 9.4]{DF} and has nonreal roots. Thus $\mathbb Q(2^{1/e})$ is not Galois over $\mathbb Q$ and cannot lie in the abelian extension $K/\mathbb Q$. In either case $L\neq K$. The automorphism of $K$ taking $\xi$ to $\xi^{e+1}$ therefore has an extension to $L$ which moves $2^{1/e}$. Since it fixes $\xi^2$, it fixes no root of $X^e-2$. The Chebotarev density theorem \cite{SL} applied to its conjugacy class gives infinitely many primes in the required progression for which $X^e-2$ has no root modulo $p$.
	
	Now fix an odd $f$. Since $p\mid 2^{f\ell}-1$ and $2^{fi}-1$ has at most $fi$ distinct prime divisors, the number of primes $p\leq X$ with $\ell\leq(\log_2p)^2$ is at most $\sum_{1\leq i\leq(\log_2 X)^2}fi=O((\log X)^4)$. By the prime number theorem for arithmetic progressions, the primes with $\ell>(\log_2p)^2$ have relative density one among the primes $p\equiv1\pmod f$.
	
	Write $\Omega_n$ for the number of self-dual codes of length $n=2p$ or $2p+2$ in the corresponding family. By Theorem~\ref{SDcount},
	\[
	\frac{\Omega_n}{2^{e/2}}=
	\begin{cases}
		(1+2^{-\ell/2})^{e/\ell},&\ell\text{ even},\\
		(1-2^{-\ell})^{e/(2\ell)},&\ell\text{ odd}.
	\end{cases}
	\]
	Both expressions tend to one for $\ell>(\log_2p)^2$, since $e2^{-\ell/2}$ tends to zero. For $f=1$, $\ell=\ord_p(2)$, so $2^\ell\geq p+1$ and, for even $\ell$, $2^{\ell/2}\geq p-1$ as $2^{\ell/2}\equiv-1\pmod p$. The logarithm of the ratio is then $O(1/\ell)$, which tends to zero along all odd primes.
	
	We estimate the number $\Omega'_n$ of these codes containing a nonzero word of weight at most $\delta n$. Write the word as $({\bf u},{\bf v})$ or $(\alpha,{\bf u},\beta,{\bf v})$ and let $u(x),v(x)$ correspond to ${\bf u}$ and ${\bf v}$, respectively. In the bordered case ${\bf v}={\bf u}R+\alpha{\bf h}$. Since $1+\zeta^j+\cdots+\zeta^{(p-1)j}=0$ for $1\leq j<p$, in both cases $v(\zeta^j)=u(\zeta^j)\rho_i$ for $j\in C_i$.
	
	For $0\leq t<e/\ell$, put $E_t=\bigcup_{i=0}^{\ell-1}C_{t+i\kappa}$. Let $S$ consist of those $t$ for which $u(\zeta^j)\neq0$ for some $j\in E_t$, and put $s=|S|$. If $S$ is empty, then $1+x+\cdots+x^{p-1}$ divides $u(x)$, so ${\bf u}={\bf 0}$ or ${\bf h}$. When ${\bf u}={\bf 0}$, a nonzero word requires $\alpha=1$ and ${\bf v}={\bf h}$. Thus the weight is at least $p$ in either case, and $s\geq1$ for large $p$.
	
	For each $t\in S$, choose $j\in C_{t+i\kappa}$ with $u(\zeta^j)\neq0$. The quotient $v(\zeta^j)/u(\zeta^j)=\rho_t^{2^i}$ determines $\rho_t$. By the proof of Theorem~\ref{SDcount}, for even $\ell$ each of these $s$ parameters has $2^{\ell/2}+1$ independent choices before the word is prescribed. For odd $\ell$ the cosets occur in pairs with reciprocal values and $2^\ell-1$ choices per pair. The word determines at least $s/2$ pairs. Thus in either case the proportion of self-dual codes containing the word is at most $(2^\ell-1)^{-s/2}$.
	
	For fixed $S$, both ${\bf u}$ and ${\bf v}$ belong to the binary cyclic code $D_S$ of length $p$ with defining zeros $\zeta^j$ for $j\in\F_p^*\setminus\bigcup_{t\in S}E_t$. The $E_t$ are disjoint, each of size $f\ell$ and closed under multiplication by two. Hence $\dim D_S=fs\ell+1$. The cyclic shifts of an information set of $D_S$ cover each coordinate equally often. Taking the same shifts in both copies gives a balanced system for $D_S\times D_S$. Put $\delta_p=(1+1/p)\delta$. By \cite{FL}, at most $2^{2(fs\ell+1)H_2(\delta_p)}$ pairs in this product have weight at most $2p\delta_p$.
	
	Summing over $S$ and allowing four choices of $(\alpha,\beta)$ in the bordered case, we obtain
	\[
	\frac{\Omega'_n}{\Omega_n}
	\leq 4\cdot 2^{2H_2(\delta_p)}
	\sum_{s=1}^{e/\ell}\binom{e/\ell}{s}
	\left(\frac{2^{2f\ell H_2(\delta_p)}}{\sqrt{2^\ell-1}}\right)^s.
	\]
	Since $2fH_2(\delta)<1/2$, the fraction in parentheses is at most $2^{-c\ell}$ for some $c>0$ and all sufficiently large $p$. For $\ell>(\log_2p)^2$ the sum is at most $(1+2^{-c\ell})^{e/\ell}-1=o(1)$, as $e<p$. For each such prime choose a self-dual code of largest minimum distance in each form. The relative minimum distances of the chosen codes eventually exceed every fixed $\delta<H_2^{-1}(1/(4f))$, as required.
\end{proof}

\begin{rem}
	For $f=1$, each cyclotomic class consists of a single element. Thus the pure codes reduce to ordinary double circulant codes, and Theorem~\ref{SDasymp} recovers the bound $H_2^{-1}(1/4)$ obtained by Alahmadi et al.~\cite{AOS} for binary self-dual double circulant codes. Their proof relies on Artin's conjecture, whereas ours only requires $\ord_p(2)>(\log_2p)^2$, which holds for a set of primes of density one. Moreover, the same bound holds for the bordered form.
\end{rem}

Zhang et al. \cite{Z} studied self-dual double circulant codes from fourth power residues. To study the corresponding LCD codes, we determine $\nu({\bf m})$ for all ${\bf m}\in\F_2^5$.

\begin{lem}\label{pairs}
	Let $p=4f+1$ be an odd prime. Then, in $\F_2$,
	\begin{equation}\label{pair}
		\sum_{0\leq i<j\leq 3}\eta_i\eta_j=\begin{cases}
			0,&p\equiv 1,13\pmod {16},\\
			1,&p\equiv 5,9\pmod {16}.
		\end{cases}
	\end{equation}
\end{lem}
\begin{proof}
	The left hand side is the sum of $\zeta^{x+y}$ over the $6f^2$ unordered pairs $\{x,y\}$ with $x$ and $y$ belonging to distinct cyclotomic classes. For any $u,v\in\F_p^*$, multiplication by $v/u$ permutes the cyclotomic classes and maps the pairs with sum $u$ bijectively onto those with sum $v$. Thus each nonzero element of $\F_p$ occurs equally often as a sum.
	
	If $f$ is even, then $-1\in C_0$ and no pair has sum zero. Hence each nonzero sum occurs $6f^2/(4f)=3f/2$ times. If $f$ is odd, then $-1\in C_2$ and there are $(p-1)/2=2f$ pairs of the form $\{x,-x\}$. Each nonzero sum occurs $(6f^2-2f)/(4f)=(3f-1)/2$ times.
	
	The pairs of sum zero make no contribution in characteristic two. Since $\sum_{j=1}^{p-1}\zeta^j=1$, the required sum is zero for $f\equiv0,3\pmod4$ and one for $f\equiv1,2\pmod4$. The result follows from $p=4f+1$.
\end{proof}

For ${\bf m}=(m_0,m_1,m_2,m_3,m_4)$ put ${\bf c}=(c_0,c_1,c_2,c_3)$, where $c_i=m_0+m_{i+1}$. By \eqref{period} and \eqref{rho}, $\rho_t=\sum_{i=0}^3 c_i\eta_{i+t}$. A cyclic shift of ${\bf c}$ merely permutes the four $\rho_t$ cyclically. Up to such shifts there is one vector of each weight $0,1,3,4$, and two of weight two, according as the ones are consecutive or opposite.

\begin{theorem}\label{quartic}
	Let $p=4f+1$ be an odd prime and let ${\bf c}=(c_0,c_1,c_2,c_3)$, where $c_i=m_0+m_{i+1}$. The values of $\nu({\bf m})$ for ${\bf c}$, up to cyclic shifts, are given in Table~\ref{tab:nu}.
\end{theorem}
\begin{table}[htbp]
	\centering
	\caption{The values of $\nu({\bf m})$ for $e=4$.}\label{tab:nu}
	\setlength{\tabcolsep}{7pt}
	\begin{tabular}{@{}cccrrrrrr@{}}
		\toprule
		$p\bmod 16$&$\kappa$&$\ell$&\multicolumn{6}{c}{${\bf c}=(c_0,c_1,c_2,c_3)$}\\
		\cmidrule(l){4-9}
		&&&$0000$&$1000$&$1100$&$1010$&$1110$&$1111$\\
		\midrule
		$1$&$0$&$1$&0&1&2&2&3&4\\
		$9$&$0$&$1$&0&3&2&2&1&4\\
		$1$&$2$&$2$&0&2&0&2&0&4\\
		$9$&$2$&$2$&0&0&0&2&2&4\\
		$5$&$1,3$&$4$&0&4&0&0&0&4\\
		$13$&$1,3$&$4$&0&0&0&0&4&4\\
		\bottomrule
	\end{tabular}
\end{table}

\begin{proof}
	Since $\rho_t=\sum_{s=0}^3c_s\eta_{s+t}$, a cyclic shift of ${\bf c}$ induces a cyclic shift of the $\rho_t$ and leaves $\nu({\bf m})$ unchanged. By the supplementary law for $2$, we have $2\in C_0\cup C_2$ for even $f$ and $2\in C_1\cup C_3$ for odd $f$. We shall use the identity
	\[\sum_{0\leq i<j\leq3}\eta_i\eta_j
	=(\eta_0+\eta_2)(\eta_1+\eta_3)+\eta_0\eta_2+\eta_1\eta_3.\]
	
	{\bf Case 1.} $2\in C_0$. In this case $\varepsilon=0$ and $\eta_i^2=\eta_i$ for all $i$. Since $\sum_{i=0}^3\eta_i=1$, either one or three of the $\eta_i$ are equal to one. The sum of their pairwise products is zero in the former case and one in the latter case. By Lemma~\ref{pairs}, for $p\equiv1\pmod{16}$ exactly one of the $\eta_i$ is equal to one, so $\nu({\bf m})=w_H({\bf c})$. For $p\equiv9\pmod{16}$, each $\rho_t$ is the sum of three entries of ${\bf c}$, with a different entry omitted each time. Hence $\nu({\bf m})=w_H({\bf c})$ if $w_H({\bf c})$ is even, and $\nu({\bf m})=4-w_H({\bf c})$ otherwise.
	
	{\bf Case 2.} $2\in C_2$. Since $\eta_i^2=\eta_{i+2}$, both $\eta_0+\eta_2$ and $\eta_1+\eta_3$ belong to $\F_2$, and their sum is one. Replacing $\zeta$ by $\zeta^b$ if necessary, we may assume that $\eta_0+\eta_2=1$ and $\eta_1+\eta_3=0$, since this replacement only permutes the $\rho_t$ cyclically. Thus $\eta_0^2=\eta_0+1$, $\eta_0\eta_2=1$ and $\eta_1=\eta_3\in\F_2$. The sum of the six pairwise products is therefore $1+\eta_1$. By Lemma~\ref{pairs}, we have $\eta_1=1$ for $p\equiv1\pmod{16}$ and $\eta_1=0$ for $p\equiv9\pmod{16}$.
	
	Since $\rho_{t+2}=\rho_t^2$ and $\varepsilon=0$, it suffices to consider $\rho_{-i}$ for $i=0,1$. We have
	\[\rho_{-i}=(c_i+c_{i+2})\eta_0+c_{i+2}+(c_{i+1}+c_{i+3})\eta_1.\]
	As $\eta_0\notin\F_2$, we have $\rho_{-i}=1$ if and only if $c_i=c_{i+2}$ and $c_i+(c_{i+1}+c_{i+3})\eta_1=1$. Each such $i$ contributes two to $\nu({\bf m})$. For $1100$, neither opposite pair satisfies the first condition, whereas for $1010$, only the pair of ones satisfies both conditions. For $1000$ and $1110$, the equal opposite pair satisfies both conditions when $\eta_1=1$ and $\eta_1=0$, respectively. Finally, $0000$ and $1111$ give $\nu({\bf m})=0$ and $4$, respectively.
	
	{\bf Case 3.} $2\in C_1\cup C_3$. In this case $\ell=4$, $\varepsilon=2$ and $\rho_{i+2}=\rho_i^4$. Since $\rho_i\rho_{i+2}=\rho_i^5$ and the four $\rho_i$ are conjugate, $\nu({\bf m})$ is four if $\rho_0^5=1$ and zero otherwise. By Remark~\ref{normal}, $\eta_0,\ldots,\eta_3$ form a normal basis of $\F_{16}$ over $\F_2$. It remains to determine the coordinates of the five fifth roots of unity with respect to this basis.
	
	Let $x=\eta_0+\eta_2$ and $y=\eta_0\eta_2$. Then $x^2=1+x$, $x(1+x)=1$, $y=\eta_0^5$ and $y^2=\eta_1\eta_3$. It follows that
	\[\sum_{0\leq i<j\leq3}\eta_i\eta_j=1+y+y^2.\]
	
	If $p\equiv5\pmod{16}$, then $y+y^2=0$ by Lemma~\ref{pairs}. Since $\eta_0\neq0$, we have $y=\eta_0^5=1$. Taking conjugates gives $\eta_i^5=1$ for all $i$. The five distinct roots are therefore $1,\eta_0,\eta_1,\eta_2,\eta_3$. Since $1=\sum_{i=0}^3\eta_i$, their coordinate vectors have weights four and one.
	
	If $p\equiv13\pmod{16}$, then $y+y^2=1$. Hence $(x+y)^2=x+y$ and
	\[(1+\eta_0)^5=(1+\eta_0)(1+\eta_2)=1+x+y\in\F_2.\]
	Since $\eta_0\neq1$, we have $(1+\eta_0)^5=1$. Taking conjugates shows that the five roots are $1$ and $1+\eta_i$ for $0\leq i\leq3$. As $1+\eta_i=\sum_{j\neq i}\eta_j$, their coordinate vectors have weights four and three. This completes the proof.
\end{proof}

When $p\equiv5,13\pmod{16}$, we have $\ell=4$, and Theorem~\ref{SDcount} gives five self-dual codes of each form. Their parameters are determined below.

\begin{cor}\label{fourSD}
	Let $p=4f+1$ be an odd prime. Apart from the codes given in Theorem~\ref{noexist}, the fourth power residue pure and bordered double circulant self-dual codes over $\F_2$ are given by the following choices:
	\begin{itemize}
		\item If $p\equiv5\pmod{16}$, then $m_0=0$, $w_H(m_1,m_2,m_3,m_4)=1$ for the pure form, and $a=0$, $m_0=1$, $w_H(m_1,m_2,m_3,m_4)=3$ for the bordered form.
		\item If $p\equiv13\pmod{16}$, then $m_0=0$, $w_H(m_1,m_2,m_3,m_4)=3$ for the pure form, and $a=0$, $m_0=1$, $w_H(m_1,m_2,m_3,m_4)=1$ for the bordered form.
	\end{itemize}
\end{cor}
\begin{proof}
	For even $f$, the result follows from Theorem~\ref{noexist}. Suppose that $f$ is odd. The pure code is self-dual if and only if $\nu({\bf m})=4$ and $\tau=1$. Since $\sum_{i=0}^3c_i=\sum_{i=1}^4m_i$ in $\F_2$, we have $\tau=m_0+\sum_{i=0}^3c_i$. If ${\bf c}=(1,1,1,1)$, then $m_0=1$ and $m_1=\cdots=m_4=0$. By the last two rows of Table~\ref{tab:nu}, the remaining choices of ${\bf c}$ have weight one for $p\equiv5\pmod{16}$ and weight three for $p\equiv13\pmod{16}$. In either case, $m_0=0$ and $(m_1,m_2,m_3,m_4)={\bf c}$. The parameters for the bordered form are obtained by replacing each $m_i$ by $1+m_i$ and taking $a=0$, as in the proof of Theorem~\ref{SDcount}.
\end{proof}
\begin{exa}\label{fourEx}
Let $b=2$. By Corollary~\ref{fourSD}, we obtain the following self-dual codes.
\begin{itemize}
\item If $p=13$, ${\bf m}=(0,0,1,1,1)$ and ${\bf m}'=(1,0,0,0,1)$, then the parameters of the codes with generator matrices $P_{13}({\bf m})$ and $B_{13}(0,{\bf m}')$ are $[26,13,6]$ and $[28,14,6]$, respectively.
\item If $p=29$, taking the same vectors ${\bf m}$ and ${\bf m}'$, we obtain $[58,29,10]$ and $[60,30,10]$ codes, respectively.
\item If $p=37$, ${\bf m}=(0,0,0,0,1)$ and ${\bf m}'=(1,0,1,1,1)$, then the parameters of the codes with generator matrices $P_{37}({\bf m})$ and $B_{37}(0,{\bf m}')$ are $[74,37,10]$ and $[76,38,12]$, respectively.
\end{itemize}
\end{exa}

\section{LCD codes}\label{LCD}

We first use Lemma~\ref{hulls} and Theorem~\ref{number} to characterize and count the LCD codes of the two forms.
\par\nopagebreak
\begin{theorem}\label{LCDtest}
	Let $p=ef+1$ be an odd prime and
	${\bf m}\in\F_2^{e+1}$. The pure code generated by
	$P_p({\bf m})$ is LCD if and only if
	$\tau=\nu({\bf m})=0$, while the bordered code generated
	by $B_p(a,{\bf m})$ is LCD if and only if
	$\nu({\bf m})=0$ and $(a,\tau)\neq(0,0)$.
	
	The number of binary $e$-th power residue pure double
	circulant LCD codes is
	\begin{itemize}
		\item $(2^\ell-1)^{e/\ell}$, if $f$ is even;
		\item $(2^\ell-2^{\ell/2}-1)^{e/\ell}$, if $f$ is odd
		and $\ell$ is even;
		\item $(4^\ell-2^\ell+1)^{e/(2\ell)}$, if $f$ and
		$\ell$ are both odd.
	\end{itemize}
	The number of bordered codes is three times the number
	of pure codes.
\end{theorem}
\begin{proof}
	By Lemma~\ref{hulls}, the hull dimension of the pure code is zero if and only if $\nu({\bf m})=\tau=0$. For the bordered form, the hull dimension is positive when $a=\tau=0$ and is equal to $f\nu({\bf m})$ otherwise. By Theorem~\ref{number}, the numbers of LCD codes of the two forms are the constant terms of $(1+z)F(z)$ and $(3+z^2)F(z)$, respectively, which are $F(0)$ and $3F(0)$.
\end{proof}
\begin{theorem}\label{asymp}
	Let $p=ef+1$ run through odd primes.
	\begin{enumerate}
		\item For fixed $e>1$, neither the proportion of pure LCD codes nor that of bordered LCD codes has a limit as $p$ tends to infinity.
		
		\item For fixed $f$, the numbers of pure and bordered LCD codes are asymptotic to $2^e$ and $3\cdot2^e$, respectively, on a set of relative density one among the primes $p\equiv1\pmod f$. The corresponding proportions tend to $1/2$ and $3/4$. For $f=1,2$, these results hold along all odd primes.
		
		\item For fixed $f$ and $0<\delta<H_2^{-1}(1/(2f))$, the proportion of LCD codes of either form with relative minimum distance greater than $\delta$ tends to one along the same set of relative density one. In particular, both forms give infinite families of rate $1/2$ with asymptotic relative minimum distance at least $H_2^{-1}(1/(2f))$.
	\end{enumerate}
\end{theorem}
\begin{proof}
	By Theorem~\ref{LCDtest}, the proportions of pure and bordered LCD codes are $F(0)/2^{e+1}$ and $3F(0)/2^{e+2}$, respectively. Thus $F(0)$  takes the value 1 infinitely many times, and takes infinitely many values  $\ge 2, $ and cannot admit a limit.The first assertion follows.
	
	Fix $e>1$ and take $p\equiv1\pmod{2e}$. Then $f$ is even and $F(0)=(2^\ell-1)^{e/\ell}$, which equals one if $2\in C_0$ and exceeds one otherwise. Let $K$ and $L$ be the splitting fields of $X^{2e}-1$ and $(X^{2e}-1)(X^e-2)$ over $\mathbb Q$, respectively. As in the proof of Theorem~\ref{SDasymp}, $K\subsetneq L$. Apart from finitely many primes, $p$ splits completely in $K$ if and only if $p\equiv1\pmod{2e}$. Among these primes, those splitting completely in $L$ are precisely the ones with $2\in C_0$. Both cases occur infinitely often by the Chebotarev density theorem \cite{SL}.
	
	Now fix $f$. By Theorem~\ref{LCDtest}, we have $1-F(0)/2^e=O(e/(\ell 2^{\ell/2}))$. As in the proof of Theorem~\ref{SDasymp}, the primes satisfying $\ell>(\log_2p)^2$ form a set of relative density one among the primes $p\equiv1\pmod f$. For these primes $F(0)\sim2^e$. If $f=1,2$, then $2^\ell\geq p-1$. Further, $2^{\ell/2}\geq p-1$ when $f=1$ and $\ell$ is even. The corresponding formulas in Theorem~\ref{LCDtest} give $1-F(0)/2^e=O(1/\ell)$. Since $\ell$ tends to infinity with $p$, the second assertion follows.
	
	For the last assertion, take $\ell>(\log_2p)^2$ and retain the notation in the proof of Theorem~\ref{SDasymp}. We need only count the LCD codes containing a given nonzero word of weight at most $\delta n$. As before, the word determines $\rho_t$ for each $t\in S$. By Lemma~\ref{inverse}, the remaining $e/\ell-s$ representatives give at most $2^{e-s\ell}$ choices of ${\bf m}$ for fixed $\tau$. Since $\tau=0$ in the pure case and $(a,\tau)\neq(0,0)$ in the bordered case, the word belongs to at most $2^{e-s\ell}$ pure LCD codes and $3\cdot2^{e-s\ell}$ bordered LCD codes.
	
	Let $\Omega'_n$ denote the number of LCD codes of length $n$ with minimum distance at most $\delta n$. Applying the same weight estimate to $D_S\times D_S$ and allowing four choices of $(\alpha,\beta)$ in the bordered case, we obtain
	\[
	\begin{aligned}
		\Omega'_n
		&\leq12\sum_{s=1}^{e/\ell}\binom{e/\ell}{s}
		2^{e-s\ell+2(fs\ell+1)H_2(\delta_p)}\\
		&=12\cdot2^{e+2H_2(\delta_p)}
		\left[(1+2^{-\ell(1-2fH_2(\delta_p))})^{e/\ell}-1\right],
	\end{aligned}
	\]
	where $\delta_p=(1+1/p)\delta$. Since $2fH_2(\delta)<1$, we have $1-2fH_2(\delta_p)>c$ for some $c>0$ and all sufficiently large $p$. Thus $\Omega'_n=o(2^e)$, as $(1+2^{-c\ell})^{e/\ell}-1=o(1)$. The result follows from $F(0)\sim2^e$ by choosing, for each such prime, an LCD code of largest minimum distance in each form.
\end{proof}

When $f$ is even, we can determine $\nu({\bf m})$ directly from $r(x)$ without computing the periods $\eta_s$.

\begin{lem}\label{even}
	Let $p=ef+1$ be an odd prime with $f$ even. Then $\tau=m_0$ and
	\begin{equation}\label{gcd}
		f\nu({\bf m})=\deg\gcd(1+r(x),1+x+\cdots+x^{p-1}).
	\end{equation}
	Moreover, the following assertions hold.
	\begin{itemize}
		\item $\nu({\bf m})=e$ if and only if $m_1=\cdots=m_e=1+m_0$.
		\item If $\ell=e$, then $\nu({\bf m})=0$ if and only if $(m_1,\ldots,m_e)\neq(1+m_0,\ldots,1+m_0)$.
		\item If $\ell=1$, then $\nu({\bf m})=0$ if and only if $m_0=m_1=\cdots=m_e$.
	\end{itemize}
\end{lem}
\begin{proof}
	Since $f$ is even, we have $\tau=m_0$ and $\varepsilon=0$, so $\nu({\bf m})$ is the number of indices $t$ satisfying $\rho_t=1$. The roots of $1+x+\cdots+x^{p-1}$ are the $p-1$ distinct elements $\zeta^j$, $1\leq j\leq p-1$. For $j\in C_t$, we have $1+r(\zeta^j)=1+\rho_t$. Thus each $t$ with $\rho_t=1$ gives exactly $f$ common roots of the two polynomials, and the degree of their greatest common divisor is $f\nu({\bf m})$.
	
It follows that $\nu({\bf m})=e$ if and only if $1+x+\cdots+x^{p-1}$ divides $1+r(x)$. Since $\deg r(x)\leq p-1$, we have
\[1+r(x)=(1+m_0)(1+x+\cdots+x^{p-1}).\]
Comparing coefficients, this identity holds if and only if $m_1=\cdots=m_e=1+m_0$.
	
	If $\ell=e$, all the $\rho_t$ are conjugate, so either all of them are equal to one or none is. The second assertion follows from the first. If $\ell=1$, then $\rho_t\in\F_2$ for all $t$. Hence $\nu({\bf m})=0$ if and only if all the $\rho_t$ vanish, or equivalently, $1+x+\cdots+x^{p-1}$ divides $r(x)$. As above, this holds if and only if $r(x)=m_0(1+x+\cdots+x^{p-1})$, that is, $m_0=m_1=\cdots=m_e$.
\end{proof}

For $1<\ell<e$ and $f$ even, all the vectors ${\bf m}$ satisfying $\nu({\bf m})=0$ can also be obtained by choosing $\rho_u\in\F_{2^\ell}\setminus\{1\}$ for $0\leq u<e/\ell$ in \eqref{recover}. When $e$ is an odd prime, the two cases $\ell=1$ and $\ell=e$ suffice.

\begin{theorem}\label{oddprime}
Let $p=ef+1$ and $e$ be odd primes. An $e$-th power residue pure double circulant code with generator matrix $P_p({\bf m})$ is LCD over $\F_2$ if and only if one of the following two conditions is satisfied.
\begin{itemize}
\item $2\notin C_0$, $m_0=0$ and $(m_1,\ldots,m_e)\neq(1,\ldots,1)$.
\item $2\in C_0$ and ${\bf m}=(0,0,\ldots,0)$.
\end{itemize}
\end{theorem}
\begin{proof}
As $e$ is odd, $f$ is even and $\tau=m_0$. By Theorem~\ref{LCDtest} we need $m_0=0$ and $\nu({\bf m})=0$. If $2\notin C_0$, then $\ell>1$ and $\ell\mid e$, so $\ell=e$ since $e$ is prime. Lemma~\ref{even} excludes just $(1,\ldots,1)$ from the last $e$ entries. If $2\in C_0$, then $\ell=1$ and all entries must equal $m_0=0$.
\end{proof}

\begin{theorem}\label{oddprimeB}
	Let $e$ and $p=ef+1$ be odd primes. An $e$-th power residue bordered double circulant code with generator matrix $B_p(a,{\bf m})$ is LCD over $\F_2$ if and only if one of the following conditions holds.
	\begin{itemize}
		\item $2\notin C_0$, $m_0=1$ and $(m_1,\ldots,m_e)\neq(0,\ldots,0)$.
		\item $2\notin C_0$, $m_0=0$, $a=1$ and $(m_1,\ldots,m_e)\neq(1,\ldots,1)$.
		\item $2\in C_0$ and ${\bf m}=(1,1,\ldots,1)$.
		\item $2\in C_0$, $a=1$ and ${\bf m}=(0,0,\ldots,0)$.
	\end{itemize}
	In the first and third cases, $a$ is arbitrary in $\F_2$.
\end{theorem}
\begin{proof}
	Since $e$ is odd, $f$ is even and hence $\tau=m_0$. By Theorem~\ref{LCDtest}, the code is LCD if and only if $\nu({\bf m})=0$ and $(a,m_0)\neq(0,0)$.
	
	If $2\notin C_0$, then $\ell=e$ since $e$ is prime. By Lemma~\ref{even}, we have $\nu({\bf m})=0$ if and only if $(m_1,\ldots,m_e)\neq(1+m_0,\ldots,1+m_0)$. Taking $m_0=1$ with either value of $a$, or $m_0=0$ with $a=1$, gives the first two conditions.
	
	If $2\in C_0$, then $\ell=1$. By Lemma~\ref{even}, the condition $\nu({\bf m})=0$ is equivalent to $m_0=m_1=\cdots=m_e$. Thus ${\bf m}=(1,1,\ldots,1)$ with either value of $a$, or ${\bf m}=(0,0,\ldots,0)$ with $a=1$. This completes the proof.
\end{proof}

\begin{rem}\label{cube}
For $e=3$, Theorem~\ref{oddprime} gives \cite[Theorem 4.2]{SBS}. The first three conditions in Theorem~\ref{oddprimeB} agree with \cite[Theorem 4.4]{SBS}. When $2$ is a cube modulo $p$, one further choice is $a=1$ and ${\bf m}=(0,0,0,0)$. Indeed, $R={\bf 0}$ and the last matrix in the preceding proof is $I_{p+1}$. The complete list in this case is therefore
\[(a,{\bf m})=(0,(1,1,1,1)),\quad (1,(1,1,1,1)),\quad (1,(0,0,0,0)).\]
\end{rem}

\begin{exa}\label{seven}
	Let $p=7$, $e=3$ and $b=3$. Then $C_0=\{1,6\}$, $C_1=\{3,4\}$ and $C_2=\{2,5\}$. Let $\zeta\in\F_8$ satisfy $\zeta^3=\zeta+1$. Then $\zeta^4=\zeta^2+\zeta$, $\zeta^5=\zeta^2+\zeta+1$ and $\zeta^6=\zeta^2+1$. Hence
	\[\eta_0=\zeta^2+\zeta+1,~\eta_1=\zeta^2+1,~\eta_2=\zeta+1.\]
	Since $2\in C_2$, we have $\ell=3$. Choose $\tau=0$ and $\rho_0=\zeta$. By Lemma~\ref{inverse}, we have $m_0=0$ since $f=2$. Noting that $\Tr(\zeta)=\zeta+\zeta^2+\zeta^4=0$, $\Tr(\zeta^2)=0$ and $\Tr(1)=1$, we obtain
	\[(m_1,m_2,m_3)=(\Tr(\zeta^2+1),\Tr(1),\Tr(\zeta^2+\zeta))=(1,1,0).\]
	Since none of the conjugates $\zeta,\zeta^2,\zeta^4$ is equal to one, we have $\nu({\bf m})=0$. Thus the codes generated by $P_7({\bf m})$ and $B_7(1,{\bf m})$ are LCD, while the code generated by $B_7(0,{\bf m})$ has a hull of dimension two.
\end{exa}

We now consider the fourth power residue codes, for which the LCD conditions can be read from Table~\ref{tab:nu}.

\begin{cor}\label{fourLCD}
	Let $p=4f+1$ be an odd prime and let ${\bf c}$ be as in Theorem~\ref{quartic}. A fourth power residue pure (resp. bordered) double circulant code over $\F_2$ is LCD if and only if $\tau=0$ (resp. $(a,\tau)\neq(0,0)$) and one of the following conditions holds.
	\begin{itemize}
		\item $2\in C_0$ and ${\bf c}=(0,0,0,0)$.
		\item $p\equiv9\pmod{16}$, $2\in C_2$, and either $w_H({\bf c})\leq1$ or ${\bf c}$ is a cyclic shift of $(1,1,0,0)$.
		\item $p\equiv1\pmod{16}$, $2\in C_2$, and either $w_H({\bf c})\in\{0,3\}$ or ${\bf c}$ is a cyclic shift of $(1,1,0,0)$.
		\item $p\equiv5\pmod{16}$ and $w_H({\bf c})\in\{0,2,3\}$.
		\item $p\equiv13\pmod{16}$ and $w_H({\bf c})\in\{0,1,2\}$.
	\end{itemize}
\end{cor}
\begin{proof}
	By Theorem~\ref{LCDtest}, it remains to determine the vectors ${\bf c}$ satisfying $\nu({\bf m})=0$. For $2\in C_0$, the only such vector is $0000$ by Table~\ref{tab:nu}. For $2\in C_2$, the zero entries correspond to $0000$, $1100$ and $1000$ when $p\equiv9\pmod{16}$, and to $0000$, $1100$ and $1110$ when $p\equiv1\pmod{16}$. Taking their cyclic shifts gives the first three conditions. The remaining two conditions follow directly from the last two rows of the table.
\end{proof}

\begin{samepage}
	\begin{exa}
		Let $p=17$, $e=4$ and $b=3$. Since $2\equiv3^{14}\pmod{17}$, we have $2\in C_2$. Take ${\bf m}=(0,1,1,0,0)$ and $(0,1,0,1,0)$. Although the corresponding circulant matrices have the same row weight eight, the values of $\nu({\bf m})$ are zero and two, respectively, by Table~\ref{tab:nu}. Thus the first pure code is LCD, while the second has a hull of dimension eight. For the bordered form, $\tau=0$ in both cases, and the corresponding hull dimensions are zero and eight if $a=1$, and two and ten if $a=0$.
	\end{exa}
\end{samepage}

Before giving further examples, we note that the binary LCD codes considered here are formally self-dual (FSD), that is, they have the same weight enumerators as their duals. For other constructions of LCD codes and formally self-dual codes with small hulls, see \cite{FSD1,FSD2}. In fact, these codes are equivalent to their duals \cite{BGH}. Let $U$ be the permutation matrix corresponding to the permutation of $\Z_p$ taking $i$ to $-i$. Since $R$ is circulant, we have $URU^T=R^T$. For the bordered form, the same argument applies upon replacing $U$ by $\operatorname{diag}(1,U)$, as ${\bf h}U={\bf h}$ and $-1=1$ in $\F_2$. Thus, if $(I,M)$ is the generator matrix of the code, applying the corresponding permutation to both halves and reordering the rows gives $(I,M^T)$. Interchanging the two halves yields $(M^T,I)$, a generator matrix of the dual code.

Different orders of cyclotomy may yield the same circulant matrix. If $d\mid e$, then each class $b^s\langle b^d\rangle$ is the union of the classes $C_{s+jd}$ for $0\leq j<e/d$. Hence the matrix in \eqref{Cp} can also be obtained at order $d$ if and only if $m_{i+d}=m_i$ for $1\leq i\leq e$. The smallest such order is the least period of $(m_1,\ldots,m_e)$. For instance, the vector $(0,0,1,0,0,1,0,0,1,0)$ at order nine gives the same matrix as $(0,0,1,0)$ at order three, since $C_1\cup C_4\cup C_7=b\langle b^3\rangle$.

\begin{exa}\label{nineteen}
	Let $p=19$ and $b=2$. Since $\ord_{19}(2)=18$, we have $\ell=e$ for $e=1,3,9$. In each case $f$ is even, and by Theorem~\ref{LCDtest} the numbers of pure LCD codes are $1$, $7$ and $511$, respectively. Of the $511$ codes, $504$ have least order nine. Multiplying the coordinate indices in both halves by $b$ amounts to a cyclic shift of $(m_1,\ldots,m_9)$. The $504$ vectors of period nine therefore form $56$ orbits under cyclic shifts. The remaining seven vectors form one orbit of size one and two orbits of size three. Thus there are $59$ orbits in all.
	
	Of the seven cubic residue pure double circulant LCD codes, the one corresponding to ${\bf m}=(0,0,0,0)$ has minimum distance one, while the other six have minimum distance seven. The code corresponding to ${\bf m}=(0,1,0,1)$ was given in \cite[Example 4.3]{SBS}. Taking $e=9$ and ${\bf m}=(0,0,0,0,1,1,0,1,0,1)$, we obtain a pure double circulant FSD LCD code with parameters $[38,19,8]$.
\end{exa}

Further examples of LCD codes obtained from higher orders of cyclotomy are given in Table~\ref{tab:lcd}. Here $b$ is the least positive primitive root modulo $p$, and ${\bf m}$ is written as $m_0m_1\cdots m_e$. If several vectors attain the same largest minimum distance, we list the lexicographically first one. Both values of $a$ were considered for the bordered form, and all the codes listed in the last two columns can be obtained with $a=1$.

\begin{table}[htbp]
	\centering
	\caption{Some $e$-th power residue double circulant FSD LCD codes.}\label{tab:lcd}
	\setlength{\tabcolsep}{4.5pt}
	\small
	\begin{tabular}{@{}rrrrcccc@{}}
		\toprule
		&&&&\multicolumn{2}{c}{Pure form}&\multicolumn{2}{c}{Bordered form}\\
		\cmidrule(lr){5-6}\cmidrule(l){7-8}
		$p$&$e$&$b$&$\ell$&${\bf m}$&$[2p,p,d]$&${\bf m}$&$[2p+2,p+1,d]$\\
		\midrule
		17&4&3&2&00011&$[34,17,7]$&00011&$[36,18,8]$\\
		41&4&6&2&00011&$[82,41,13]$&00011&$[84,42,14]$\\
		11&5&2&5&000011&$[22,11,5]$&000011&$[24,12,6]$\\
		31&5&3&5&000011&$[62,31,11]$&000011&$[64,32,11]$\\
		41&5&6&5&000101&$[82,41,13]$&000011&$[84,42,12]$\\
		29&7&2&7&00001111&$[58,29,10]$&00000011&$[60,30,10]$\\
		43&7&3&7&00000011&$[86,43,13]$&00000011&$[88,44,14]$\\
		19&9&2&9&0000110101&$[38,19,8]$&0000010011&$[40,20,8]$\\
		23&11&5&11&000001011011&$[46,23,9]$&000001011011&$[48,24,9]$\\
		\bottomrule
	\end{tabular}
\end{table}

\begin{samepage}
	\begin{exa}
		Since $2^{10}\equiv1\pmod{31}$ and $2^{14}\equiv1\pmod{43}$, $2$ is a cubic residue modulo both $31$ and $43$. For $e=3$, the unique pure double circulant LCD code has minimum distance one. All three bordered double circulant LCD codes given in Remark~\ref{cube} have minimum distance two. Indeed, if $R={\bf 0}$, each of the last $p$ rows of $B_p(1,{\bf 0})$ has weight two. If $R=J_p$, the sum of any two of the last $p$ rows has weight two. Since no row of the right half of the generator matrix is zero, none of these codes contains a word of weight one. Larger minimum distances are obtained by taking higher orders of cyclotomy. For $p=31$, $e=5$ and ${\bf m}=(0,0,0,0,1,1)$, the codes generated by $P_{31}({\bf m})$ and $B_{31}(1,{\bf m})$ have parameters $[62,31,11]$ and $[64,32,11]$, respectively. Similarly, for $p=43$, $e=7$ and ${\bf m}=(0,0,0,0,0,0,1,1)$, we obtain FSD LCD codes with parameters $[86,43,13]$ and $[88,44,14]$.
	\end{exa}
\end{samepage}

\section{Conclusion}

We have determined the hull dimensions of binary double circulant codes from cyclotomy of order $e$, in both pure and bordered forms. For $e$ an odd prime or $e=4$, we have given explicit conditions on ${\bf m}$ and $a$ for self-duality and LCDness. For fixed $f$, the proportions of pure and bordered LCD codes tend to $1/2$ and $3/4$, respectively, on a set of relative density one among the primes $p\equiv1\pmod f$. The enumeration gives asymptotically good LCD codes for every fixed $f$ and asymptotically good self-dual codes for every fixed odd $f$.

It would be interesting to obtain explicit conditions for self-duality and LCDness for other composite orders. Another problem is to give lower bounds on the minimum distance of these codes for fixed $e$ and varying $p$.

\noindent
{\bf Declaration of AI use:} The authors used chatGPT (Open AI) for  several technical proofs. All the AI-assisted content was reviewed, verified, and revised by the authors, who take full responsibility for the results, the arguments, and the final form of the article.

\end{document}